\documentclass[10pt,letterpaper,compsoc,conference]
 {isqed27}

\usepackage{cite}
\usepackage{amsmath,amssymb,amsfonts}
\usepackage{algorithmic}
\usepackage{graphicx}
\usepackage[dvipsnames]{xcolor}
\usepackage[final]{microtype}
\usepackage[italic]{mathastext}
\usepackage{libertine}
\usepackage[T1]{fontenc}
\usepackage{textcomp}
\usepackage[varqu,varl]{zi4}
\usepackage[all]{nowidow}
\usepackage[auth-lg,affil-it]{authblk}
\usepackage[keeplastbox]{flushend}
\usepackage{fancyhdr}

\begin{document}


\title{Leveraging Collective Communication to Relieve Straggler Situation in Hybrid Parallel LLM Training}





\author{
Khoa Ho\\
Department of Computer Science and Engineering\\
University of North Texas\\
Denton, TX, USA\\
\texttt{KhoaHo@my.unt.edu}
\and
Hui Zhao\\
Department of Computer Science and Engineering\\
University of North Texas\\
Denton, TX, USA\\
\texttt{hui.zhao@unt.edu}
}




\maketitle
\pagestyle{plain}


\begin{abstract}
Graphical Processing Units (GPUs) are the most popular hardware accelerators for artificial intelligence (AI) training today. 
As both AI models and their training data sets have grown greatly in size and no longer suitable for training on a single GPU, distributed training becomes the standard wherein a model is "sharded" among multiple GPUs under one or more common parallelism paradigms such as data-, tensor-, pipeline-, sequence-parallel, etc.
During distributed training, GPUs will need to periodically communicate and synchronize their execution state and data. 
A hybrid tensor- and sequence-parallelism approach will require multiple collective communication operations such as AllReduce (AR), ReduceScatter (RS), and AllGather (AG). 
As effective bandwidth is often the top priority, the bandwidth-optimal ring algorithms are the most used for these operations.
Ring algorithms are symmetric and synchronous by design, as they assume that all involved devices in the same parallel dimension are of the same capability, assigned evenly divided workloads, and would have closely comparable execution.
However, in practice, execution speed can and often does vary considerably among the ranks, with the slowest rank hindering the progress of all others and dictating the performance of the whole group. This is known as the straggler effect, or straggler problem.

In a straggler-situation, the symmetric and synchronous approach to collective communication becomes inefficient, wasting GPUs’ resource-time, as other ranks are busy-waiting for the straggler, i.e. "occupied" but not producing useful output.
Furthermore, with a straggler present, certain communication optimization techniques become counterproductive as they exacerbate the already-bottlenecked straggler.
We propose switching to an asymmetric and (semi-)asynchronous communication approach to mitigate the straggler effect and improve overall training performance.
\end{abstract}

\section{Introduction}
\begin{figure}[t]
  \centering
  \includegraphics[width=\linewidth]{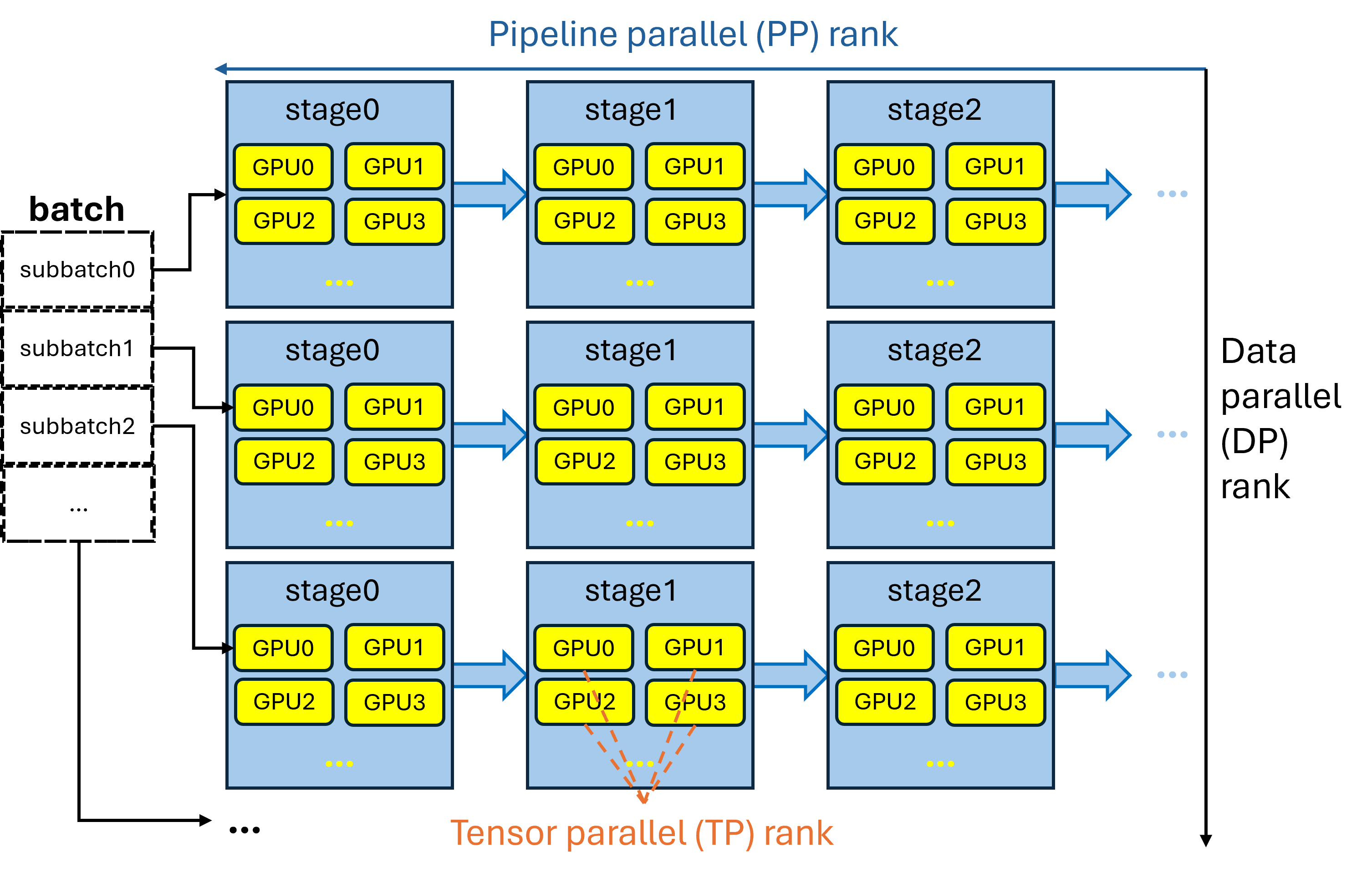}
  \vspace{-20pt}
  \caption{Common Hybrid Data, Pipeline, \& Tensor Parallelism Setup. Additionally, Sequence Parallelism can be activated in the Tensor Parallel dimension}
  \label{fig:HyBridParallelism}
  \vspace{-15pt}
\end{figure}
Generative artificial intelligence is becoming progressively more prevalent as it is integrated into various aspects of our daily life. 
At the core of generative AI are large generative models, such as large language models (LLMs), which have grown rapidly in size in recent years. 
The training workload for any of such models requires distributed computation on many -- sometimes up to tens of thousands of -- GPUs.
Often, a workload will be distributed using hybrid parallelism -- i.e. a combination of multiple parallelism paradigms, the most common of which include data-, tensor-, pipeline-, and sequence-parallelism -- as depicted in Figure~\ref{fig:HyBridParallelism}.

Most training frameworks in production assume a homogeneous execution environment -- meaning that, for each parallel group, the parallel ranks have the same compute capabilities and memory capacity.
The framework will distribute the training workload evenly or nearly evenly among the ranks and expect a relatively well-synchronized execution.
This assumption is not always true and often leads to the unsuspected waste of GPUs' resource-time. 

To characterize such wastes and their effects in practice, in this work, we perform detailed profiling and analysis of sample LLM training workloads of varied sizes on a homogeneous group of Nvidia GPUs. 
The profiling report of the said execution from Nvidia Nsight Systems~(NSYS) profiler shows the discrepancies in timing of each group of "counterpart kernels" -- which are kernels belonging to the same phase of execution -- while being executed on different GPUs.
We observed that small gaps in the execution time of multiple kernels are propagated and stacked up to eventually appear as large gaps in communication kernels -- which are the synchronization point -- between different ranks, as shown in Figure~\ref{fig:StackingGaps}.
What entails is the phenomenon commonly known as the straggler problem, where one or a few ranks are significantly slower, forcing other ranks in the group to stand idle while waiting for them, and eventually degrading the performance of the entire group. 

As the straggler problem can account for a substantial portion of LLM training costs, research efforts exist in a variety of directions on how to reduce its impacts~\cite{10kGPUs,straggler_whatif,stragglar}.
However, the LLMs, and the AI domain in general, are in a time of rapid development, with new changes taking place on a yearly, or even monthly basis.
Every development, such as a new parallelism paradigm or new software/hardware optimization technique, can introduce unknown factors that complicate the straggler problem, invalidating previous mitigation methods, and making a case for new ones.
In this work, we will explore one such case -- namely, distributed LLM training under hybrid tensor and sequence parallelism executed on GPUs of a relatively new generation (H100), which has advanced hardware capabilities integrated to optimize the training process.
Additionally, we analyze related software optimization techniques that bring new complication factors to the straggler problem in these GPUs.

%
%

\section{Distributed LLM training under different parallel modes, optimization techniques, and constraints}
\begin{figure*}[t]
  \centering
  \includegraphics[width=0.9\linewidth, height=2.5cm]{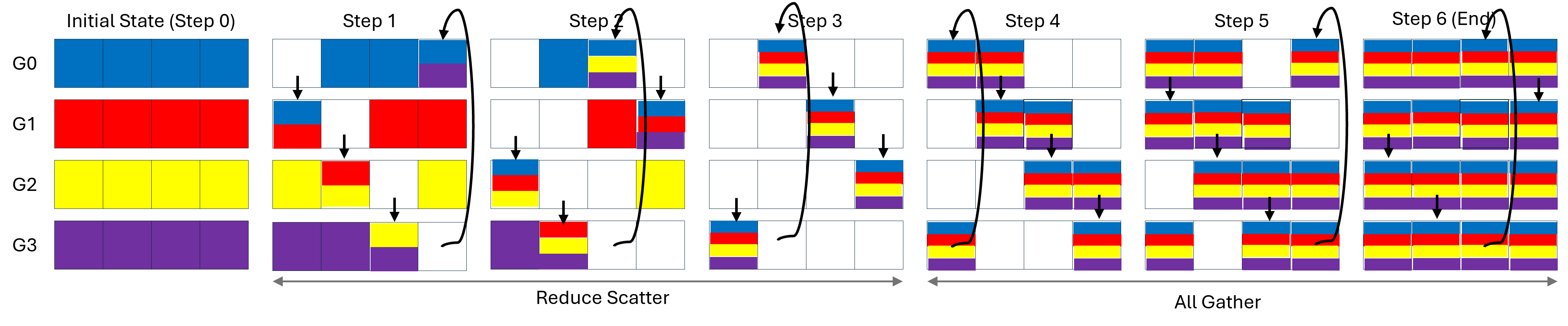}
  \vspace{-10pt}
  \caption{Baseline Ring AllReduce operation for group of 4 parallel ranks, which can be decomposed into an equivalent pair of ReduceScatter (Step 1-3) and AllGather (Step 4-6).}
  \label{fig:baseRingAR}
  \vspace{-10pt}
\end{figure*}

To understand how inefficiencies arise and how they are often hidden in LLM distributed training, we first reviewed the background and key factors in both theory and practice.

\subsection{Common parallelism paradigms for distributed training}
With both AI models and the datasets used for their training growing larger every generation, it has become standard practice for distributed training to apply multiple parallelism paradigms in combination, i.e. hybrid parallelisms, as shown in Figure~\ref{fig:HyBridParallelism}.

The first type of parallelism commonly used in hybrid is data parallelism (DP), where a model's parameters are replicated among the data parallel ranks, while the input data batches are divided among them. Fully-sharded-data-parallelism (FSDP) is an enhanced version of DP, where, beside the models' parameters, the gradients and optimizer states are also divided among the ranks. 
Basic DP uses only AllReduce to synchronize the gradients only during the backward pass, whereas FSDP uses a more complicated mix of AllReduce, ReduceScatter, and AllGather on both forward and backward passes.

The second type is pipeline parallelism (PP), where the model is divided into sequential stages, and each parallel rank handles one of those stages. 
For PP, each rank can include more than one GPU, with each GPU being a tensor-parallel (TP) rank within the PP rank, while each pipeline stage includes one or more layers, depending on the per-rank memory capacity. 
Pipeline parallelism applies point-to-point communication, or parallel-point-to-point if each PP rank includes multiple GPUs.

The third type is tensor parallelism, where a layer of a model is divided among the ranks, with each rank being a single GPU. 
At the same time, the inputs/activations can be either replicated or sharded among the ranks, depending on whether the current layer is partitioned along the column or the row dimension. 
In TP base form, the ranks use the AllReduce operation to synchronize their execution on both forward and backward passes. 

The above three types of parallelism are the basic and widely applicable, but aside from those, other types of parallelism have been introduced for certain classes of models or for particular use cases, such as sequence parallelism (SP), expert parallelism (EP), and context parallelism (CP)

In sequence parallelism, the inputs/activations of a long sequence are split into multiple smaller chunks to reduce activation memory usage during processing and only reassembling the chunks into a full sequence when some computation requires it. SP is used in conjunction with and to enhance TP for maximizing memory savings, where most AllReduce operations are split into the component operations ReduceScatter and AllGather.



Expert parallelism and context parallelism use all-to-all (A2A) communication, which, while technically classified as a type of collective communication, exhibits different characteristics from AllReduce, ReduceScatter, and AllGather.
In practice, for distributed execution of LLM, the term "collectively communication" has been used primarily to refer to AllReduce, ReduceScatter, and AllGather operations, and in this work, we focused on these operations.


The algorithm most commonly used in practice for the above three collective communication operators on a multi-GPU platform is the ring algorithm, which is depicted in Figure~\ref{fig:baseRingAR}. 
The operation shown here is for each single unidirectional ring, e.g. a "channel". 
During real execution, the communication backend library, NCCL, will initialize and utilize multiple such channels in parallel to saturate the system's bus bandwidth~\cite{nccl_demyst}. 

To clarify the terminology we will be using from this point, an “operator” will refer to a whole AllReduce/ReduceScatter/AllGather that includes multiple steps or stages, while “operation” can refer to the full operator or every single small step within it, depending on the context.
Additionally, “operators” represent the high-level view of the execution process, usually depicted as some graphs, while “kernels” are the real implementation that runs on the GPUs.
Basic compilers will often compile each operator into a corresponding kernel.
However, in a highly optimized system, which utilizes a complex chain of compilers, each operator may be translated into multiple related kernels for more efficient execution on that system and/or for a particular context.
As such, an "operator" can technically include multiple "kernels". 
However, in the context of this work, we will often use these two terms interchangeably, since an operator's metrics and those of  its corresponding kernel are often proportional.

\subsection{Common platform structure and constraints for distributed training in practice}
\begin{figure}[h]
    \centering
    \scalebox{0.6}{%
    \begin{minipage}[t]{0.5\linewidth} 
        \centering
        \includegraphics[width=\linewidth]{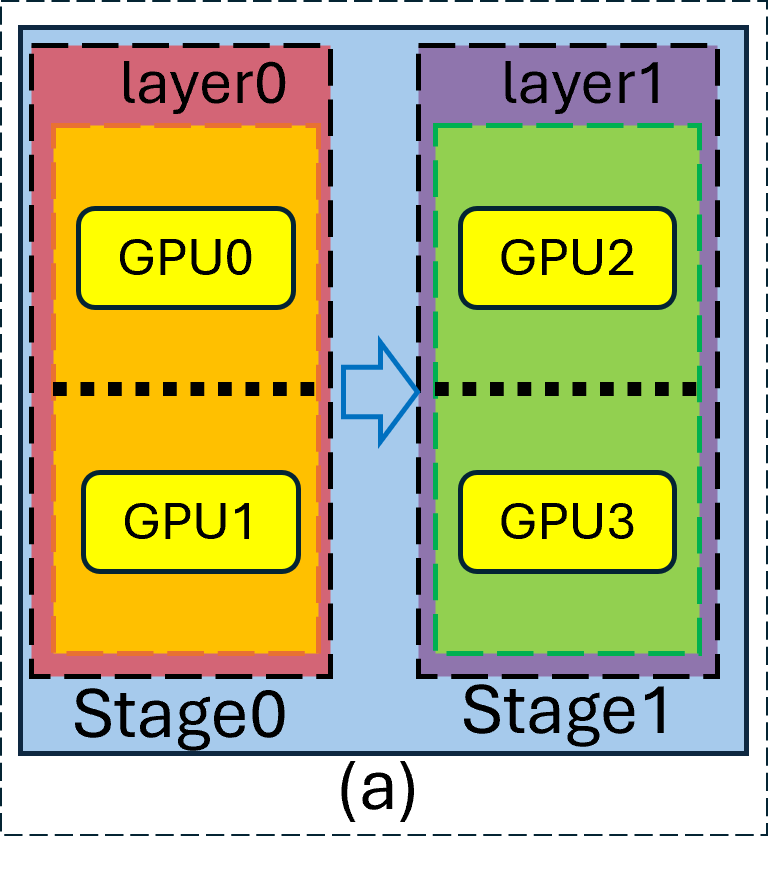}
    \end{minipage}%
    \hfill 
    \begin{minipage}[t]{0.5\linewidth}
        \centering
        \includegraphics[width=\linewidth]{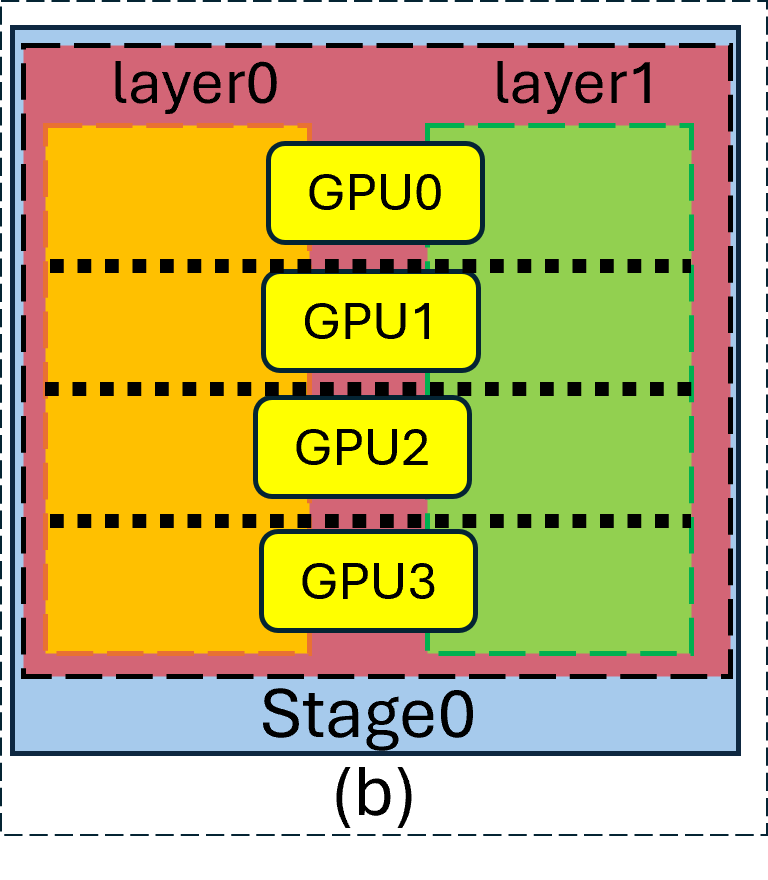}
    \end{minipage}%
    }
    \vspace{-10pt}
    \caption{(a)~Hybrid TP-PP with short pipeline stage on a single 4xGPU node. (b)~TP-only with long pipeline stage on a single 4xGPU node.}
    \label{fig:SingleNode}
    \vspace{-10pt}
\end{figure}

A cluster of GPUs for LLM training with the common hybrid of DP-PP-TP is usually set up as in Figure~\ref{fig:HyBridParallelism}. 
Each server node is equipped with multiple GPUs – generally 4 to 8 – and acts as a tensor-parallel group, in which each GPU serves a TP rank. 
Several sever nodes then form a pipeline where each node serves as an PP rank to handle a pipeline stage. 
Finally, each pipeline serves as a DP rank to process a sub-batch of data from the global batch. 
Although not shown on the figure, SP will follow the TP dimension with activations for each sequence being temporarily distributed among TP ranks. And CP and EP also apply in the same dimension as TP – with CP acting as a more permanent extended form of SP whereas EP as an equivalent replacement for TP.

Technical limitations, together with practical efficiency, impose several constraints that the distributed training setup must balance out.
The first constraint is about memory capacity and occupancy. 
Each GPU must not only fit the assigned model weights in its memory, but also have enough memory left to accommodate work-in-progress activations and buffers for communication. 
This entails that the size of each pipeline stage will be limited by the total capacity of each PP rank –- which is a TP group, and the total amount of model’s weights assigned to each TP rank -– is considerably lower than the GPU’s memory capacity.

The second constraint is on bandwidth limit and utilization. 
Due to the inter-server connections having much lower bandwidth – often one or even two orders of magnitude lower – than the intra-server links between the GPUs, and that TP ranks have relatively high volume of communication, each TP group should be kept within one server node, even if it is technically possible for a TP group to encompass GPUs in multiple server nodes.
By contrast, while it is also possible to place two or more pipeline stages – i.e. PP ranks – on the same node, as shown in Figure~\ref{fig:SingleNode}(a), doing so will not only waste the high intra-server bandwidth – as PP ranks have relatively low communication volume, but also incur extra inefficiency in the form of pipeline “bubbles” – recurring periods of time that a PP stage stand idle while waiting for its preceding stage. 
As such, it is often practically better to regroup the layers in those PP stages together as a single stage and divide them as TP ranks between the intra-server GPUs, as shown in Figure~\ref{fig:SingleNode}(b)

The next key constraint is about the coefficients for computation efficiency from both software and hardware aspects. For each LLM model, three key numbers primarily define its structure -- the hidden size (the width), the count of attention heads (the specialized branches), and the number of layers (the depth). 
There are other design details such as embedding size and how attention heads are grouped, etc., but the above three compose the main foundation. 
Among those three, the hidden size and count of attention heads can unknowingly affect the computation efficiency for the model. 
For the software aspect, the ratio between hidden size and attention head count, also known as the attention dimension, is a key factor directly affecting the software optimization techniques for LLM, such as kernel fusion~\cite{megatron-lm} and FlashAttention~\cite{fa3} (FlashAttention itself is a special type of kernel fusion, and kernel fusion techniques for AI/ML in general can trace back to~\cite{halide_pldi2013}). 
As these techniques were tailored for specific ratio values, both too low and too high ratios can render them suboptimal, or even detrimental, to the LLM training performance.

For the hardware aspect, the hidden size will determine the dimensions of the tensors, and subsequently their component matrices, which are input for matrix multiplication operations by GPU’s tensor cores (or their equivalent “matrix cores” on AMD GPUs). 
Tensor cores generally process less efficiently as the input matrices become narrower.
Although the original hidden sizes of most LLM models are wide enough for tensor cores, under tensor-parallelism, the hidden size will be divided by the number of TP ranks, resulting in many of them falling below the efficiency lower bound. 
Those constraints impose a soft limit on the models' hidden size and attention head count relative to the TP dimension of the training platform.

All of the above demonstrated two key points about distributed LLM training: 
First, efficiency is critical for the training process. 
And second, the state of efficiency is highly delicate, or fragile, as it can be easily broken. 
Hereafter, we will examine one of the issues that can compromise training efficiency – and an often inevitable one, that is.

\subsection{The Straggler Problem}
\begin{figure}
  \centering
  \includegraphics[width=\linewidth, height=2.5cm]{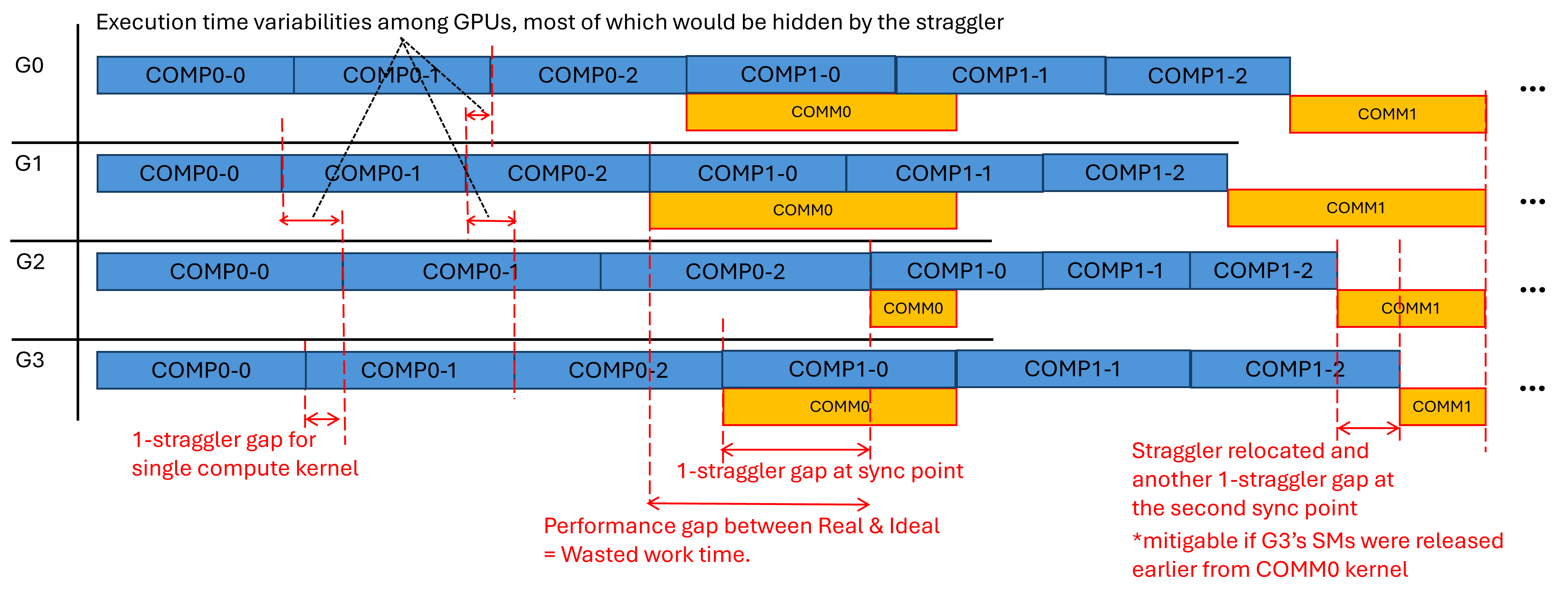}
  \caption{The small performance gaps between GPUs in consecutive Compute kernels get stacked up into a large gap in Communication kernel. Wasted work cycles are also stacked up when another rank become the straggler, which is often avoidable if that rank got its SM released earlier from busy-waiting on previous communication kernel.}
  \label{fig:StackingGaps}
  \vspace{-10pt}
\end{figure}
The Straggler Problem is well-known in the distributed computing field, and has attracted substantial research efforts, especially for the case of scaled-up domains such as cloud datacenters~\cite{10kGPUs}.  
It is defined as a situation where the performance of one or a few devices is significantly slower than the average of the group, usually above a threshold of 15-20\%.
There are various possible underlying causes for it, so identifying the exact causes would require a lengthy and complicated analysis on a case-by-case basis~\cite{straggler_whatif}. 
For large-scale domains, it is often attributed to technical issues such as faulty hardware or (micro-)variances between hardware units, which are generally inevitable but manageable with some contingency planning.
However, previous work~\cite{stragglar} has shown that straggler(s) can occur even in a “healthy” small-scale domain, such as a single server with four to eight GPUs.

Several works have also explored strategies to mitigate the straggler problem. 
However, most of them focused on data parallelism and FSDP. Some good examples are \cite{partialReduce_taming, partialReduce_stochastic, partialReduce_hetero}, each of which proposed performing some variants of “partial reduce” operations for the ranks in each subset -- grouped by relative speed -- before a “full reduce” operation of all ranks in the entire parallel group. 
Such "partial reduce" methods are only applicable to data parallelism, and not tensor parallelism, because data parallel ranks are structurally independent of each other and only require communication on the backward pass to converge model's weights, whereas tensor parallel ranks are structurally interlocked in each layer of the model and require synchronization on both forward and backward passes.

A more recently proposed technique, and the only one known, that is applicable to tensor parallelism, called StragglAR\cite{stragglar}, focuses only on AllReduce and cannot accommodate the newer hybrid tensor-and-sequence parallelism mode.
In addition to the limitations described above in applicable parallelism modes, the known straggler-handling techniques also did not consider some of the more recently developed optimizations for LLM training, from both software and hardware aspects.

We observed that, in distributed LLM training, straggler situations often manifest from the accumulation of small disparities in processing speed between parallel ranks into a substantial gap at synchronization points, as shown in Figure~\ref{fig:StackingGaps}. 
Additionally, the straggler can dynamically relocate between ranks (or more accurately, every rank can dynamically transition into the straggler status). 
Crucially, in many cases of straggler relocation, it is possible to reduce or even eliminate the loss of work cycles if the new straggler could use the compute resources it had wasted while waiting for the previous straggler.
Stated simply, certain wastes from the straggler situation can cascade from one stage to the next, but such cascading can be mitigated and the resulting losses (in terms of wasted compute cycles/resources) minimized.
We will provide more details on this point as we review certain key components of the current hardware and software for distributed LLM training. 

\subsection{The hidden limitations of current state-of-the-art hardware and software for LLM training}
\begin{figure}[t]
  \centering
  \includegraphics[width=\linewidth, height=2.5cm]{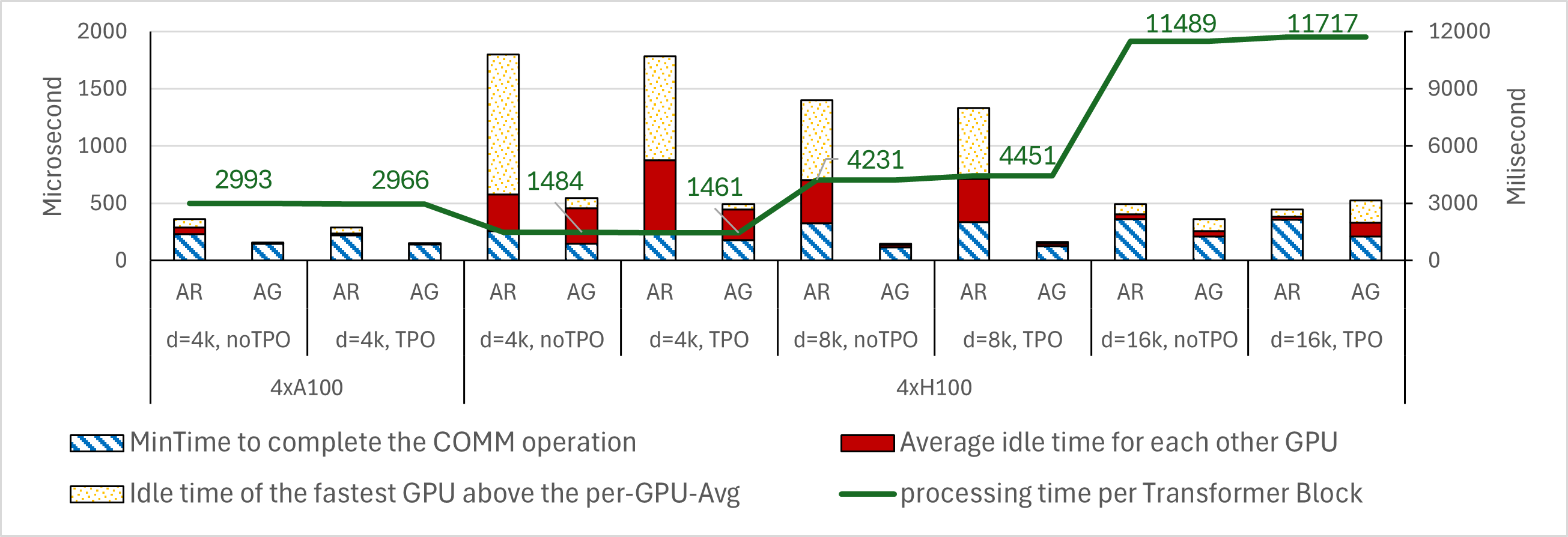}
  \caption{Gap time between slow and fast GPU in communication operators for hybrid Tensor-Sequence parallel execution, under normal communication mode vs. under tensor-parallel communication overlap.}
  \label{fig:commGapTime}
  \vspace{-10pt}
\end{figure}
NVIDIA, as a leader in the AI-technology domain, has continuously developed and released new techniques, on both hardware and software sides, to improve AI training performance.
However, many of those techniques contain hidden limitations or conflicting processing flows that can degrade training performance when applied naively.

The first example of such techniques is the hardware in-network-reduce capability, formally named SHARP (Scalable Hierachical Aggregation and Reduction Protocol) and can also be referred to as NVLS (NVLink SHARP).
This capability was first introduced in NVLink4 and NVSwitch3 to support Hopper-generation datacenter-line of GPUs –- e.g. H100.
Previously, the NCCL collective communication kernels usually occupy a significant number of streaming multiprocessors (SMs) of all involved GPUs for both orchestrating the communication steps and processing the aggregation/reduction math within each step.
Consequently, in a straggler situation, the non-straggler GPUs will waste substantial work cycles of their orchestrator SMs, which must spin-wait on the straggler. 
Importantly, this is where the chain can be broken to reduce the cascading losses in a dynamic straggler situation.

With NVLS, the aggregation and reduction math can be processed by embedded compute units on the NVSwitch3 and multicast to all ranks simultaneously, effectively reducing the number of SMs needed to handle communication on all GPUs. 
The freed-up SMs can then be utilized for other concurrent compute-heavy kernels, such as matrix multiplication (GEMM).
However, a few limitations exist for NVLS that most users are generally unaware of. 

\begin{figure}[h]
  \centering
  \includegraphics[width=0.9\linewidth, height=2cm]{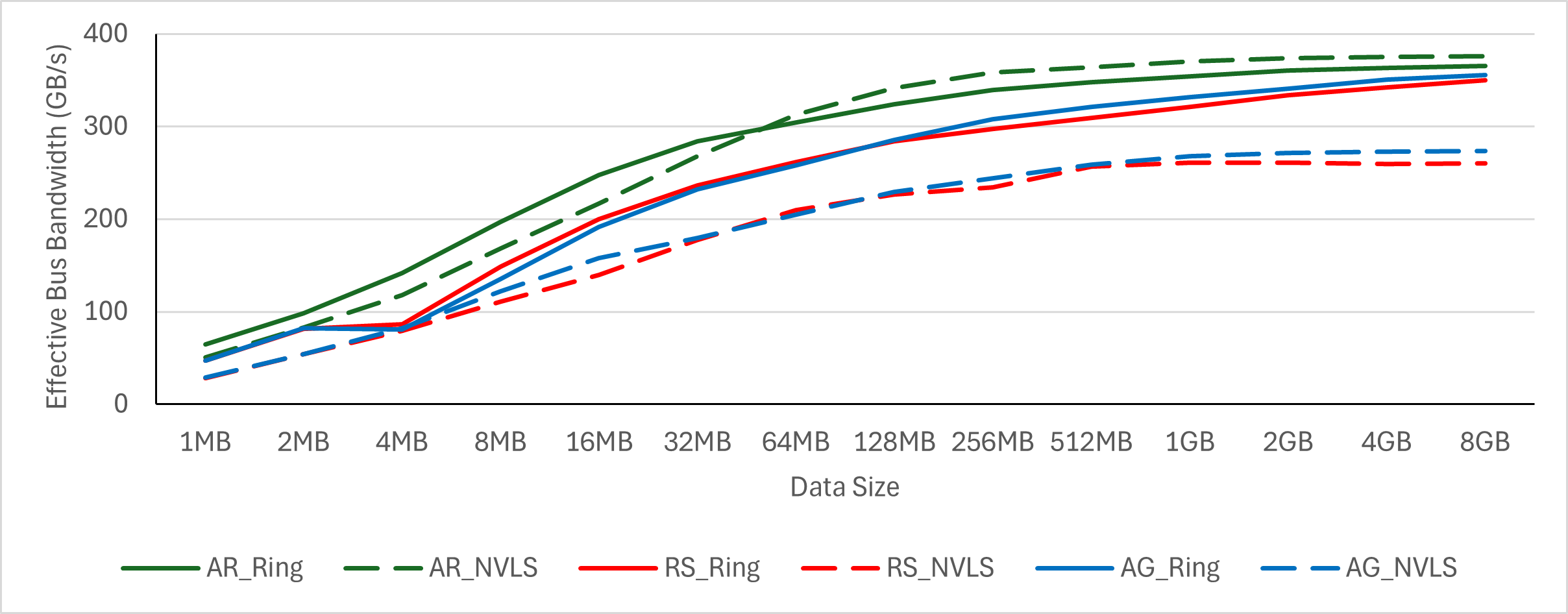}
  \vspace{-6pt}
  \caption{Effective Bus Bandwidth for AllReduce, ReduceScatter, and AllGather under ring-algorithm vs. NVLS}
  \label{fig:ncclBaseTests}
  \vspace{-10pt}
\end{figure}

Firstly, NVLS often improves the effective bus bandwidth for AllReduce, but not for the separated ReduceScatter and AllGather. 
In fact, it often degrades the effective bandwidth of these two operators by about 20-25\%, as shown in Figure~\ref{fig:ncclBaseTests}.
This limitation is often hidden from users due to the communication backend library, NCCL, automizing many aspects of the communication process. 
Typically, users will let NCCL automatically detect hardware capabilities and automatically decide on communication algorithms and protocols.
NCCL has a tendency to fall back to safer, more stable options, so often NVLS will be left unused even when the system has that hardware capability.
Counterintuitively, when NCCL is forced to use NVLS -- which can be done through configuration parameters -- the resulting performance is also often suboptimal. 
If NVLS is applied for all three types of communication kernels above, the gains in effective bus bandwidth from AllReduce will be offset by the losses in bandwidth from ReduceScatter and AllGather. 
If NVLS is applied only for AR while RS \& AG use non-NVLS methods (e.g., ring-algorithm), the constant context switches on the NVLink and NVSwitch handlers may not only offset all the potential bandwidth benefits, but also further degrade the overall performance.

The second limitation for NVLS arises from the conflicts with software optimization techniques.
As we discussed previously, current open-source software frameworks for LLM training, such as Megatron-LM, often include many different techniques to optimize training workloads.
Because such software frameworks are generally independently developed from the hardware, they do not necessarily focus on specific hardware capability or, thereof, potential conflicts with such hardware capability.
A good example for this is a recent optimization technique in Megatron-LM, called “tensor parallel communication overlap” (TPO), which essential divides many compute and communication kernels, each into multiple smaller kernels of respective types, to allow for finer-grained overlap between compute and communication.
Unfortunately, the main communication backend library, NCCL, does not support the smaller overlapped communication operations after the division, forcing the framework to pivot to another backend integrated within the transformer engine (NVTE).
Since NVTE does not support NVLS-based algorithms, the NVTE-based TPO technique will essentially disable NVLS. 
Therefore, those two hardware and software optimization techniques come into direct conflict with each other instead of being orthogonal as we would prefer them to and previously thought they were.

Additionally, while prior studies~\cite{conccl, trainingChar_micro2025} have observed that the parallel streams of compute and communication kernels in LLM's distributed execution are dynamic and highly sensitive, and require careful integration to be effective, in the context of the straggler problem, a fine-grained overlapping technique like TPO can often break the equilibrium between the parallel streams and degrade training performance instead of improve it.
This can be seen in Figure~\ref{fig:commGapTime}. 
On a system with 4x H100 GPU, for processing smaller training workloads – where each transformer block has hidden size of 4096 -- the TPO technique can improve performance slightly -- about 3\% on average. 
In the best case, which is not shown here, the improvement can be up to about 19\% for a single transformer block. 
This wide variation can be attributed to many factors, including scenarios in which a straggler did not appear. 
However, this variation implies that the TPO technique is not stable and reliable for many scenarios. 

We can also see that the TPO technique slightly decreases the operators' gap time between the straggler GPU and the other, faster GPUs. 
However, for larger workloads on the same system, where transformer blocks have hidden sizes of 8192 and 16384, the TPO technique leads to a 2\% to 5\% degradation in performance.
The case with the 16k transformer block also shows the TPO technique increasing the gap time between the straggler and other GPUs.
\begin{figure}[t]
  \centering
  \includegraphics[width=0.95\linewidth, height=2.5cm]{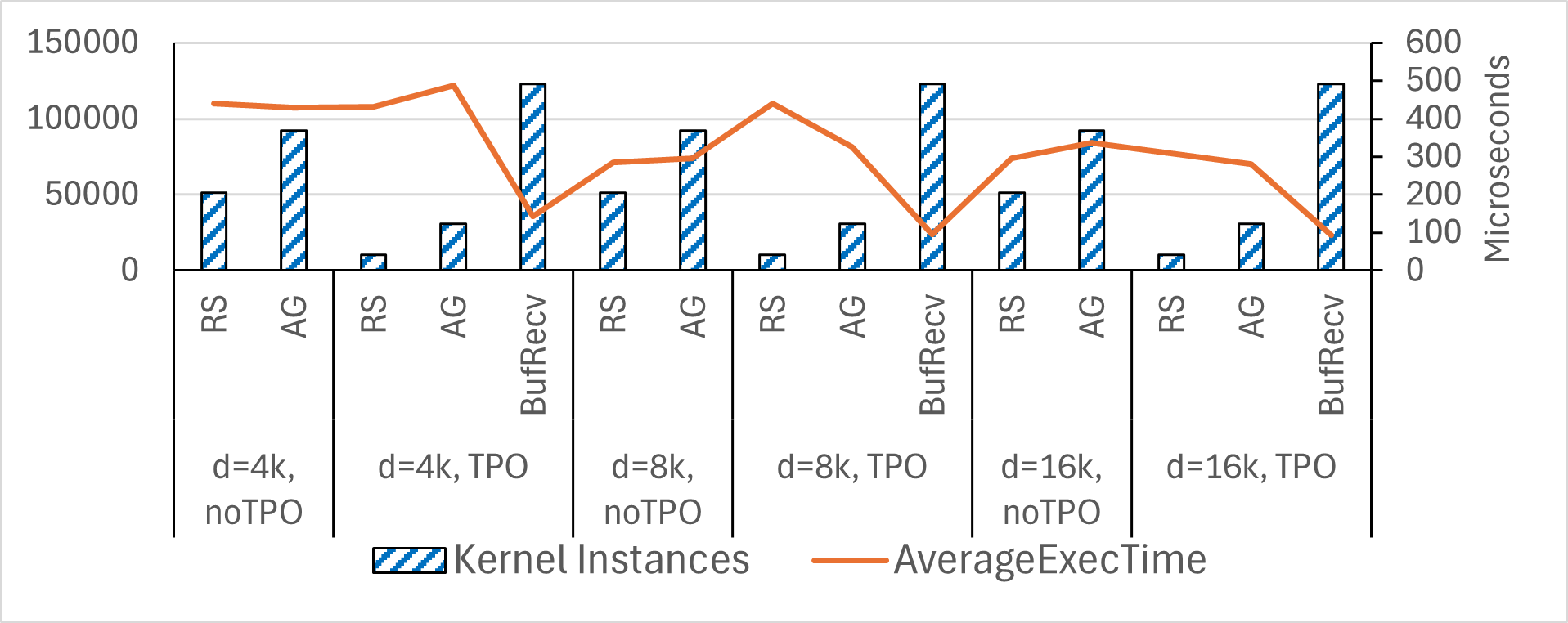}
  \caption{TPO replacing ReduceScatter \& AllGather kernels with many smaller BufferSend \&BufferReceive kernels.}
  \label{fig:kernelStats}
  \vspace{-15pt}
\end{figure}

The reason behind this is that the added TPO communication kernels, even when they are small, still require multiple SMs to execute, meaning they will take and occupy a portion of the SMs that would otherwise be allocated for the compute kernels.
Additionally, dividing a large kernel into multiple small ones will multiply the kernel launch overhead, which is hideable on the fast GPUs but not on the straggler.
Figure~\ref{fig:kernelStats} gives a kernel-perspective view to complement the operator-perspective view from Figure~\ref{fig:commGapTime}.
As previously stated, we can see from this figure that the numbers of instances of ReduceScatter and AllGather kernels are reduced in exchanges for the BufferReceive (and the paired BufferSend) kernels to communicate more finer-grained chunks of data.
On average, for each removed RS or AG kernel, the compiler would add 2.4 new kernels (1.2 for BufferSend \& 1.2 for BufferReceive), effectively increasing the launch overhead for communication operators by more than two times.
Furthermore, it is worth noting that TPO often prolongs the execution time of the remaining RS and AG kernels (and subsequently their respective communication operators) because the SMs are constantly switched/rescheduled between the parallel streams.

In summary, when TPO is applied on the straggler GPU, where the execution of the heavy compute kernels is already lagging behind,  the increased SM occupancy from the new small communication kernels and the added launch overheads will further slow down the compute kernels and the training progress of the straggler, and ultimately, the progress of the entire parallel group.
\section{Asymmetric Collective Communication}
\subsection{Straggler detection \& communication mode selection}
\begin{figure}[t]
  \centering
  \includegraphics[width=0.9\linewidth, height=2cm]{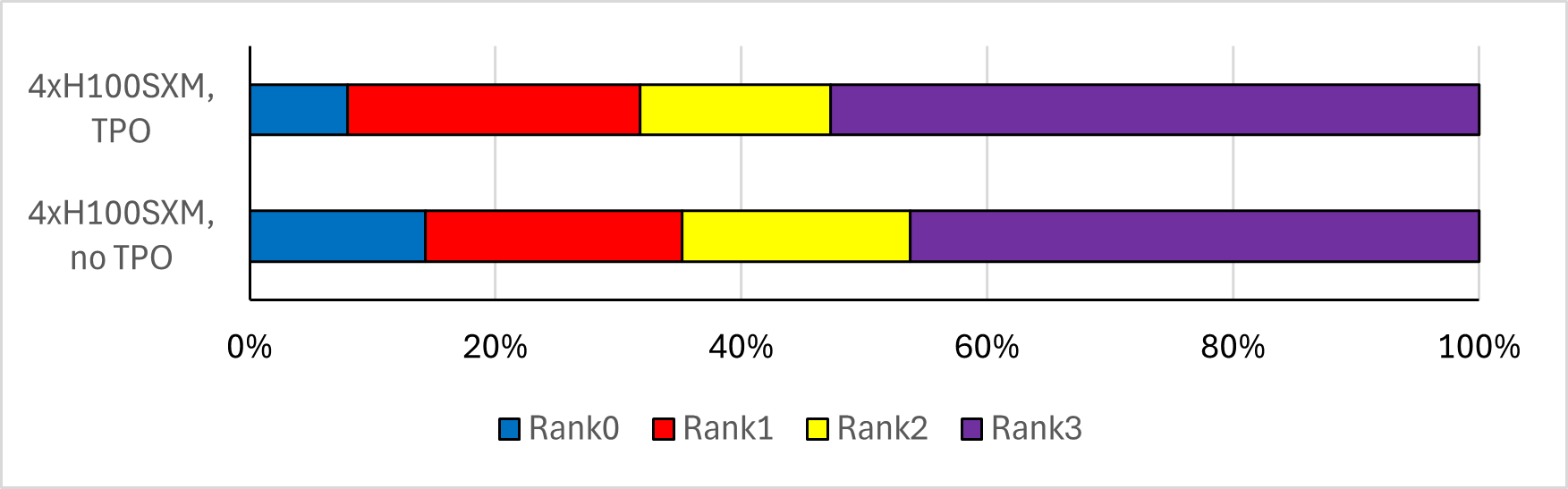}
  \vspace{-6pt}
  \caption{Dynamic straggler problem: the percentage of times that each TP rank becomes the straggler at synchronization (communication) points}
  \label{fig:dynamicStraggler}
  \vspace{-10pt}
\end{figure}
\begin{figure*}[t]
    \centering
    \scalebox{0.9}{%
    \begin{minipage}[t]{\linewidth} 
        \centering
        \includegraphics[width=\linewidth, height=2.5cm]{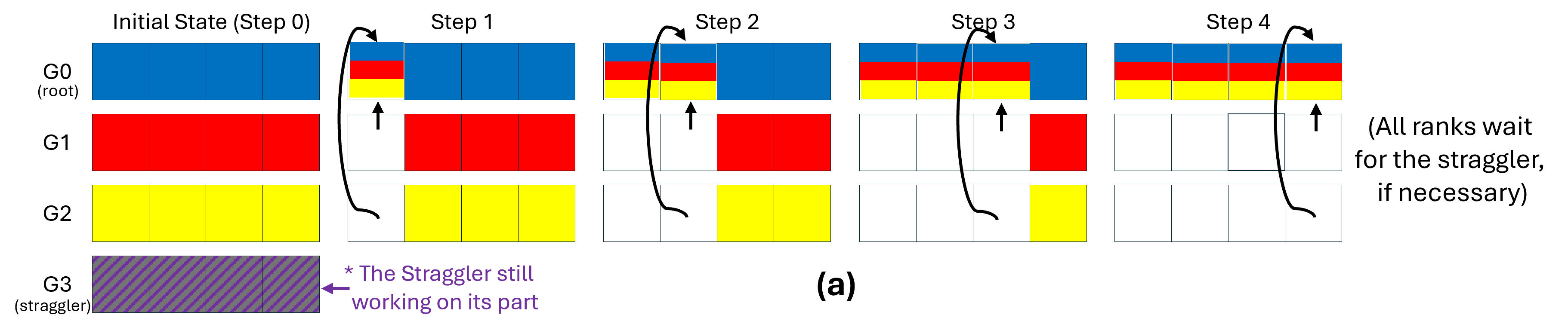}
    \end{minipage}%
    }
    \hfill 
    \scalebox{0.9}{%
    \begin{minipage}[t]{\linewidth}
        \centering
        \includegraphics[width=\linewidth, height=2.5cm]{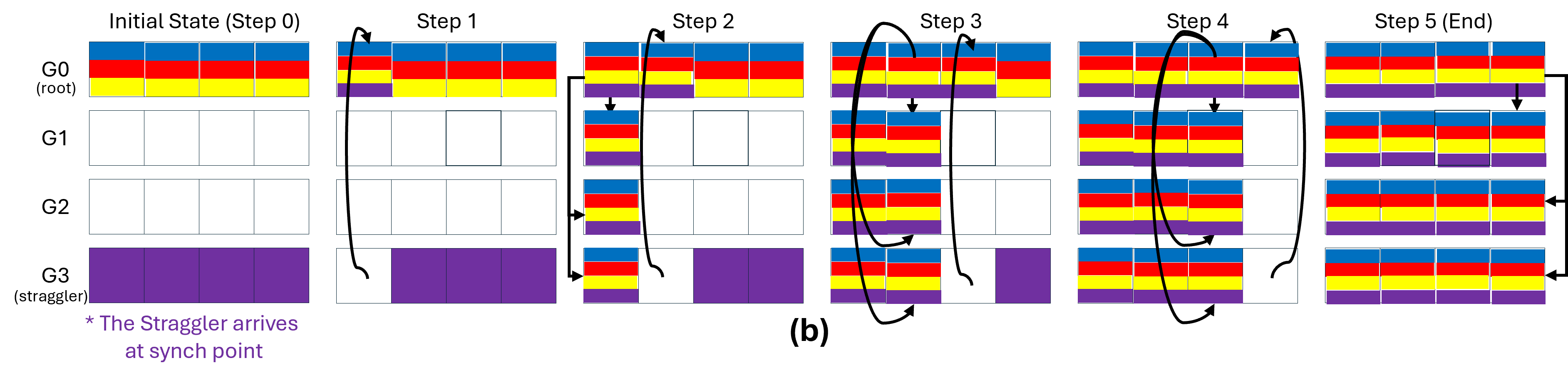}
    \end{minipage}%
    }
    \vspace{-10pt}
    \caption{(a)~Tree-based SingleGatherReduce toward Root (rank 0) while waiting for the Straggler. (b)~Tree-based SingleReduceBroadcast after the straggler has join the collective communication point; direct send/receive between Straggler and Root in parallel with broadcasting from Root.}
    \label{fig:asymmetricAR}
    \vspace{-10pt}
\end{figure*}
The straggler can be detected in at least two ways.
The first method is a coarse-grained, “delayed” detection at the end of each training iteration, where there is a long synchronization step that often also includes reporting the execution time and FLOPs of each rank.
With the straggler identified, asymmetric communication can replace normal symmetric mode during next iteration.
This method does not incur additional overheads. However, it may not be accurate as each GPU’s execution speed is coarsely aggregated for a full iteration.
In addition, the reaction is also delayed until the next iteration, which may already be too late, as the relative speeds between the GPUs can and often do change dynamically throughout an iteration, as shown in Figure~\ref{fig:dynamicStraggler}.
Therefore, we come to the second method –- a more fine-grained and near real-time detection.

For the second method, we will run a persistent kernel on one of the TP ranks. 
This will be referred to as the monitor kernel and monitor rank. 
By default, it will be rank-0, although the kernel can also be moved to the aggregate fastest rank after a certain period of time, either one or a few iterations. 
For simplicity, we will let the monitor kernel stay at rank-0 throughout the training run.
The kernel simply maintains a counter that increases whenever it is queried and a small table to track the GPUs/ranks that have accessed the counter for a communication operator. 
As part of the new branch-able communication operators, each GPU will query the counter at the monitor rank to get its speed index for the current communication operator. 
This is done through the use of direct remote memory access (NVSHMEM) -- one of NVIDIA's new hardware acceleration capabilities on the H100 GPUs -- and will bypass NCCL.
A GPU that receives speed index value of zero will know that it is the fastest rank and the one to interact with the straggler after the asymmetric communication.
A GPU receiving the index value of “N-1” will know that it is the straggler and will stay out of group communication while waiting for direct communication with the fastest rank.

After N-1 ranks –- i.e., all except the straggler –- have accessed the counter, the monitor kernel reaches an important branching point. 
If it is not configured to allow for a timeout, it will immediately multicast to the involved ranks the signal to start the communication in asymmetric mode.
If it is configured to allow for a timeout limit, it will start the countdown. 
If the slowest rank accesses the counter within the timeout limit, the monitor will broadcast the signal for starting the communication in symmetric mode. 
Otherwise, it will multicast the signal for the asymmetric mode.
The timeout limit is a reconfigurable parameter that can be fully defined by some strict limit value or auto-adjusted following the execution report after each iteration.
And after all ranks in the TP group have accessed the counter for the current communication operator, both the table and counter will be reset.

\subsection{Asymmetric AllReduce}
In symmetric AllReduce, such as ring-AllReduce, the non-straggler GPUs waste a considerable count of cycles spinning empty threads while waiting for the straggler to join the collective communication.
The key of asymmetric AllReduce is to utilize those wasted cycles to perform useful communication operations between the non-straggler ranks and achieve a “partially reduced” state, which will reduce the number of communication steps needed in the full-group AllReduce that includes the straggler. 

The fastest rank will be designated as the “root” rank, and a logical binary-tree topology will be established among the non-straggler ranks. 
Using a tree-based algorithm, the non-straggler ranks perform a SingleGatherReduce operation toward the root. 
This SingleGatherReduce will take (H + C - 1) time steps. 
For reference, a full tree-AllReduce with NCCL's chunking and pipelining algorithms will take (2H + C - 1) time steps.
In both formulas, the variable "H" is equal to the height of the tree, i.e., H = (ceil(log(N)) - 1), with N being the number of ranks, including the straggler; whereas the variable "C" is the number of chunks/slices of data.
Assuming the ring algorithm's slicing was optimal and the tree algorithm reuses the same slicing, then C=N.

This operation is meant to take place during the otherwise-idle time of the non-straggler ranks – i.e., the non-critical path -- and it is expected to be contained within that time frame only so as not to affect the total time of the full TP group's communication operator.
We opt for a tree-algorithm instead of a ring-algorithm because the number of GPU ranks in a TP group is often a power of two -- most commonly 4-8 ranks, but in some rare cases, up to 16 ranks.
When excluding the straggler, the remaining ranks will form a complete binary tree, rendering the tree-algorithm more advantageous than a then-uneven ring-algorithm.
At the end of this operation, the root rank will hold all data slices, each being reduced with corresponding components from all non-straggler ranks, as shown in Figure~\ref{fig:asymmetricAR}(a).

At this point, the non-straggler ranks will need to wait for the straggler to join the communication, and then, the remaining steps of the communication will take place as follows. 
The straggler will send each of its unreduced data slices to the root, which will perform the reduction and then broadcast the fully reduced result following a "binary tree + 1" pattern, as shown in Figure~\ref{fig:asymmetricAR}(b). 
The root will have three child nodes -- i.e. the straggler plus two non-straggler -- instead of two child nodes as in a normal binary tree. 
The two non-straggler children will have their own children, to whom they broadcast the fully reduced data chunks. 
The broadcast operation continues until it reaches the leaf nodes.
In contrast, the straggler simply keeps sending its unreduced slices to the root while receiving the fully reduced chunk in the reverse direction. 
The straggler does not communicate with any other rank.
We call this operation SingleReduceBroadcast. 

In total, it will take (H + C - 1) time steps to reach the fully-reduced state for all ranks. 
As previously stated, we assume C = N as an optimal chunking strategy, which means this algorithm will take (H + N - 1) time steps, which is shorter than the standard (2N - 2) steps in ring-AllReduce.
If the hardware platform allows for full one-to-all broadcast/multicast, the algorithm can be optimized to take only (N + 1) time steps.
However, the main communication backend on Nvidia GPUs, NCCL, has a maximum multicast capability of three destinations per step, as of version 2.28.x~\cite{nccl_repo}, so the lowest-latency broadcast graph would be a full ternary tree.
If the TP parallel group size gets above 8, a ternary tree will have advantages over a binary tree. 
Below that, due to the rounding of the tree height, a ternary tree's performance is similar to a binary tree.   

\begin{figure*}[htp]
    \centering
    \scalebox{0.9}{%
    \begin{minipage}[t]{\linewidth} 
        \centering
        \includegraphics[width=\linewidth, height=2.5cm]{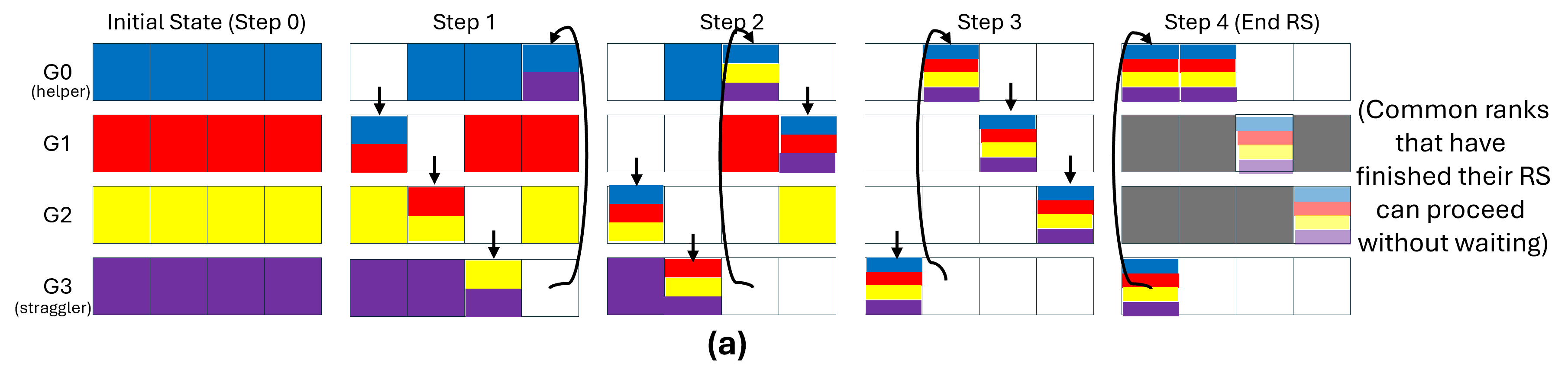}
    \end{minipage}%
    }
    \hfill 
    \scalebox{0.9}{%
    \begin{minipage}[t]{\linewidth}
        \centering
        \includegraphics[width=\linewidth, height=2.5cm]{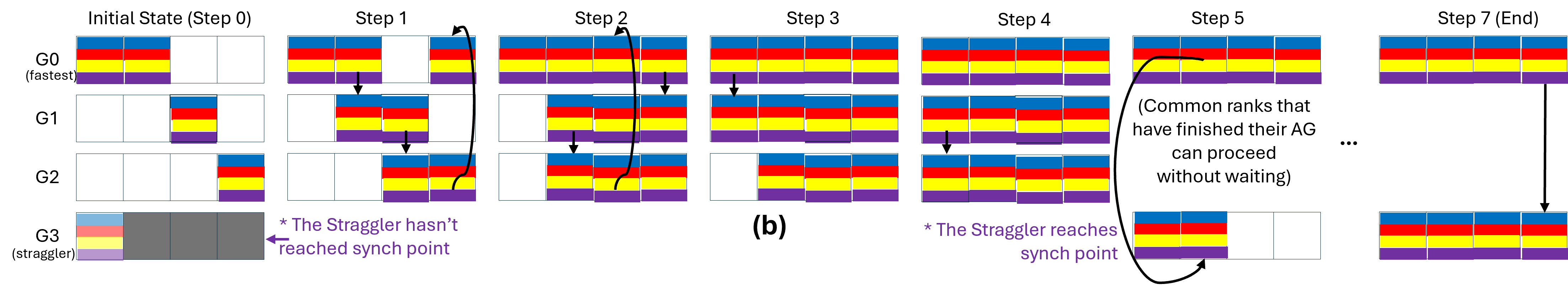}
    \end{minipage}%
    }
    \vspace{-10pt}
    \caption{(a)~Asymmetric ReduceScatter with the helper rank holding an extra fully reduced slice at the end. (b)~Asymmetric AllGather which comprises of a SubgroupGather between non-straggler ranks while waiting for the straggler and a series of direct P2P between the fastest rank and the straggler.}
    \label{fig:asymmetricRSAG}
    \vspace{-15pt}
\end{figure*}
This asymmetric AllReduce was derived from the adaptive tree-AllReduce algorithm~\cite{adaptiveTreeAR}, with modifications and optimizations made to account for the constraints of the practical platform and the capability of the communication backend (NCCL).
Particularly, in~\cite{adaptiveTreeAR}, the adaptive tree-AllReduce would set the slowest rank -- i.e. the straggler -- to be the root.
However, as we previously mentioned, LLM training workloads on GPUs will use parallel streams of kernels, with the streams on each GPU sharing SMs from the same pool. 
Assigning more heavy responsibilities for the straggler on the communication kernels will exacerbate its struggle for balancing SM allocation between compute and communication streams, possibly slowing it down further and ultimately slowing down other ranks as well.
Therefore, assigning the root responsibilities to the current fastest rank, which likely has surplus SM capacity, is a more logical choice.
Additionally, in~\cite{adaptiveTreeAR}, the authors assumed a hardware platform with a random number of nodes, 
but today practical GPU platforms (i.e., hardware side), as well as the LLM configuration (i.e., software side), heavily favor powers of two for TP parallel group size. 

We observed that in a hybrid tensor and sequence parallelism setting, most of the AllReduce operations are converted into pairs of ReduceScatter and AllGather operations. 
The remaining AllReduce operations only account for an insignificant portion of the total execution time -- less than 2\% of total iteration time.
However, when ReduceScatter and AllGather operations are optimized using asymmetric mode, the stall time caused by the straggler will not simply disappear all at once. A portion of this stall time will be “shifted forward” to the next communication point.
In essence, the AllReduce operations that come after AllGather will become the next expected bottleneck, necessitating the optimization of AllReduce as well.
Also, this asymmetric optimization for AllReduce can be a useful option for other parallel modes that rely heavily on AllReduce instead of paired ReduceScatter and AllGather, such as data parallel or tensor parallel without sequence parallel.

\subsection{Asymmetric ReduceScatter \& AllGather}
For a pair of ReduceScatter and AllGather operators, the straggler status will be checked before the start of the ReduceScatter and maintained until the end of the paired AG, instead of being reset for each operator as is in the case of AR.
Through the monitor kernel’s signals, all ranks know their current speed index and corresponding branch to take in both RS and AG kernels. 
Beside the fastest rank and the straggler, one of the straggler’s two neighboring ranks will also have extra interaction with the straggler. 
We call this rank the “helper”. 
In Figure~\ref{fig:asymmetricRSAG}, rank0 assumes the role of helper for the straggler rank3.
So, in total view, each rank will fall into one of four kinds -- namely the fastest, the slowest (a.k.a. straggler), the helper, and the common.
In our asymmetric RS kernel, there will be three branches -- one for the straggler, one for the helper, and one for the common(s). 
If the fastest rank is not coincidentally the helper, then it will also follow the common branch.

After the initial status checking and signaling, the non-straggler ranks will still wait for the straggler and follow the same flow as in the symmetric ReduceScatter. 
After N-1 steps, the common ranks will finish their RS kernel as normal, but the straggler and helper will continue for one more step.
The straggler will send its fully reduced slice of data to the helper, leaving the helper rank with two fully reduced slices instead of one as in symmetric ring-ReduceScatter, as shown in Figure~\ref{fig:asymmetricRSAG}(a).
Even though the asymmetric RS costs one extra step on two ranks, the time spent for this one extra step will usually be much shorter than what the non-straggler ranks would have to spend waiting for the straggler in a symmetric AG case.
In short, the asymmetric RS pays a small time-cost up front to reduce an anticipated larger waste.

When a ReduceScatter operator uses asymmetric mode, its paired AllGather will also follow in asymmetric mode. 
In asymmetric AllGather, the non-straggler GPUs can start and complete the collective communication among themselves without having to wait for the straggler. 
After N - 2 steps, the helper rank will have gathered all N fully reduced slices, while the other ranks have N - 1 fully reduced slices. 
At step N - 1, the helper sends out the last slice for the common ranks and it is ready for direct communication with the straggler.
After that, all common ranks can complete their communication kernel to move onto the next execution tasks. 
However, the fastest rank will remain to wait for the straggler to reach the communication point and perform direct one-to-one communication with it, which is shown in Figure~\ref{fig:asymmetricRSAG}(b).
In this case, the helper happens to also be the fastest rank -- rank0.
Since the straggler already holds one fully reduced slice from the previous ReduceScatter kernel, the fastest rank only needs to send the other N - 1 fully reduced slices to the straggler, which will take N-1 steps -- equal to the symmetric AllGather, but here it only occupies two ranks instead of all N ranks.
There is also the rare case where the straggler arrives at the communication point while other ranks are in the exclusive communication process. 
If this happens, the straggler will simply stand waiting for direct communication with the fastest rank.

\subsection{Asynchronous Querying to replace Broadcast for metadata}
The first rank in a parallel group, i.e. rank0, often is responsible for handling the metadata, such as data iterator for each batch/micro-batch, and broadcasting it to other ranks.
This operation is not symmetric, but still synchronous, and so can possibly become the next landing point for the shifted bottleneck, even though it accounts for a negligible portion of total communication volume and execution time 
(with volume in the range of KBs and taking less than 1\% total time). 
This is similar to the case we discussed previously for AR.
To resolve this, we allocate some static memory location for the metadata on one of the ranks, i.e. the "announcement board" at a handler place, and let other ranks query it using direct remote memory access (NVSHMEM). 
Similarly to previous parts, rank0 was selected as the handler to simplify the experimental design.

Additionally, to prevent data race hazards, some control flags become necessary. The flags will ensure:

(1) Other ranks cannot read the metadata while the handler rank is modifying it. 

(2) When a rank finishes reading current metadata, its ID will be placed on the accessor list. Every time the same rank tries to read, it first checks the list. If its ID is still on the list, it knows it has previously read the current metadata and will wait for the handler's update before re-read.

(3) The handler rank will not overwrite the metadata board if the accessor list does not include IDs of all ranks yet. Only when the list shows that all ranks have accessed current metadata may the handler overwrite the board with new metadata. 
After the handler finishes updating the board, it clears the accessor list, so that other ranks can start reading the new metadata.

Lastly, two announcement boards will be maintain in parallel to reflect two consecutive micro-batches. 
The two boards are handled in an alternate order. 
Together with the asymmetric communication, the two announcement boards will help make the execution asynchronous, where some faster ranks can profess further ahead and start a new micro-batch while the slowest rank is finalizing its part for the previous micro-batch.  
With the board and query system, the metadata broadcasts can be removed to avoid becoming a new synchronization bottleneck.

\section{Experimental Setup}
\begin{table}[htp]
\vspace{-15pt}
\caption{LLM Configuration Parameters}
\vspace{-5pt}
\label{table:llms}
\centering \scriptsize
\begin{tabular}{|p{0.17\textwidth}||p{0.23\textwidth}|} 
\hline
{Tensor Parallel Size} & 4\\
\hline
{Sequence Parallel} & True\\
\hline
{Hidden Size} &  4096, 8192, 16384\\
\hline
{Attention Heads} &  32, 64, 128\\
\hline
{Sequence Length} & 2048\\
\hline
{Max Position Embedding} & 2048 \\
\hline
{Attention Backend} & Flash (v2 on A100, v3 on H100~\cite{fa3})\\
\hline
{TP Communication Overlap} & True/False\\
\hline
\end{tabular}
\end{table}
\vspace{-5pt}
Our main hardware platform for experiment was a server with 4xH100SXM GPUs with 80GBs of VRAM each. 
SXM is the variant that includes NVLink and NVSwitch.
We execute training workloads for different LLM models under the Megatron-LM Framework~\cite{megatron-lm, megatron-lm_2}. 
As the full training workloads for the larger LLMs are prohibitively expensive to run, we only used shallow models with enough layers to form a single pipeline stage for each combination of hidden size, attention head count, sequence length, and embedding length. 
Additionally, since the embedding layers will account for a less significant portion of computation in production-grade models than in our experimental models, we track the execution time of the embedding layers and subtract it from each iteration time to get the execution time of only the transformer blocks, and then calculate the average time for each transformer block.
Each experimental run includes between 5 and 20 iterations, with results going through a preliminary filter to verify the presence of a straggler. 
Results for the first iteration of each run are ignored as this iteration is considered "Warm-up" phase, with high-deviation results.
The key configuration hyperparameters for the LLM training workloads are shown in Table~\ref{table:llms}.

In earlier stage, We also profiled and characterized some training workloads on another server with 4xA100SXM 80GBs VRAM for comparative study. 
However, the A100 GPUs are older and lack certain hardware capabilities -- such as direct remote memory access (NVSHMEM), NVLS, and hardware multicast -- to support these optimizations.
Therefore, we leave them out of the final evaluation.


\section{Experimental Evaluation \& Discussion}
\begin{figure}
  \centering
  \includegraphics[width=\linewidth, height=2cm]{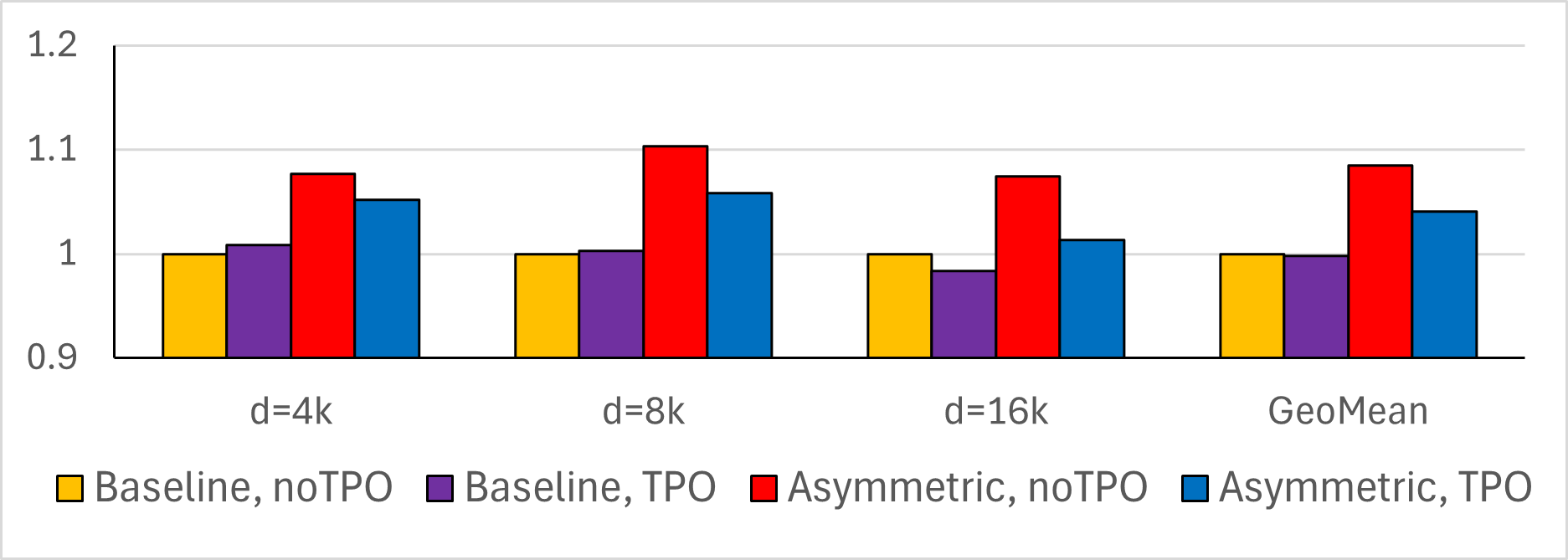}
  \caption{Performance for LLM Training Workloads under TP+SP using baseline symmetric ring collective communication vs. using new asymmetric collective communication approach. All values normalized to the respective baseline without TPO technique.}
  \label{fig:normalizedPerformance}
  \vspace{-15pt}
\end{figure}

Figure~\ref{fig:normalizedPerformance} shows the performance of the new asymmetric communication approach compared to the symmetric baseline on the hybrid TP\&SP training workloads, with and without TPO, respectively.
On average, the asymmetric methods improve the non-TPO performance by 8.4\% and the TPO performance by 4.1\%. 
The best cases for the two modes occur in the 8K-hidden-size model, with improvement up to 10.2\% and 5.9\%, respectively.

Observably, while asymmetric communication can improve performance for both TPO and non-TPO, it falls short of fully resolving the degradation that TPO is subject to in a straggler situation.
Since distributed LLM execution comprises of parallel streams of compute and communication kernels, there are inherent limitations for methods that attempt to mitigate the straggler problem from either compute or communication perspective exclusively.
A comprehensive design for straggler mitigation, in all likelihood, will need to simultaneously consider both compute (e.g. load-balancing and scheduling) and communication perspectives, which leave open opportunities for future work to explore.
\section{Related Work}
\vspace{-10pt}
Research has been undergoing for some time for the straggler problem in distributed AI/ML workloads on multi-device platforms, including other accelerator platforms aside from GPUs.
Jiang et al.~\cite{10kGPUs} provided a study on the straggler situation for large model training on mega-scale platforms with tens of thousands of accelerator devices. 
Lin et al.~\cite{straggler_whatif} gave an in-depth analysis on the potential underlying causes of stragglers for multiple scenarios.
Tuli et al.~\cite{straggler_predict} assessed the use of AI/ML models to predict and mitigate the straggler problem in cloud computing environments.
Shigang et al.~\cite{partialReduce_taming, partialReduce_stochastic} and Miao et al.~\cite{partialReduce_hetero} each proposed some variants of partial-reduce operations to mitigate the straggler effect for data parallel AI/ML workloads, while Devraj et al.~\cite{stragglar} proposed a partial-reduce for tensor parallel AI/ML execution.
Tairin et al.~\cite{straggler_revisit} provided a set of methods to automatically detect and handle multiple variants of straggler situations for distributed AI/ML training.
Senyigit et al.~\cite{stragglerMiti_pdp} investigated a more complex scenario of straggler in heterogeneous computing environment and proposed a cluster-based hybrid synchronization approach, while Luo et al.~\cite{partialReduce_cloudCREW} extended the scope of the straggler problem and partial-reduce method to cross-cloud environment.
Lastly, it is worth noting that Mamidala et al.~\cite{adaptiveTreeAR} pioneered flexible adaptive AR algorithms for general distributed computing well before the emergence of distributed AI/ML frameworks.

In the broader domain of distributed AI/ML execution, agnostic to the straggler problem, Agrawal et al.~\cite{conccl} studied the dynamic relationship between parallel streams of kernels and proposed the use of specialized DMA engines to mitigate resource contention between parallel kernels. 
Go et al.~\cite{trainingChar_micro2025} characterized the efficiency of LLM training from multiple perspectives, including how optimization techniques react to thermal conditions. 
Zhang et al.~\cite{DeAR} proposed methods for decomposing AR operators into smaller sub-operators to allow for more fine-grained pipelining and overlapping of kernels. 
Conversely, Qin et al.~\cite{chimera_isca2025} presented a diverse range of methods to fuse communication operators to shorten the pipeline in each respective hybrid parallel execution mode.
Khalilov et al.~\cite{BCnAG_SC2024} designed an unconventional collective communication algorithm that utilizes advanced hardware capabilities to optimize bandwidth and reduce pipeline bubbles from overlapping collective communication operations.
Kasan et al.~\cite{skipReduce} presented lossy algorithms that randomly skip some data chunks to reduce the number of steps in each collective communication operation while maintaining sufficient model's accuracy.

Finally, from the perspective of comprehensive analysis of hardware \& software for distributed AI/ML execution, Luo et al.~\cite{hopperBM} provided a detailed benchmarking and decomposition of the NVIDIA Hopper GPU Architecture, while Hu et al.~\cite{nccl_demyst} analyzed the internal structures of the NCCL communication backend. 
Additionally, Burtchell et al.~\cite{characterizeCudaOpenMP} presented an examination and comparison between CUDA and OpenMP's synchronization primitives, some of which are the basic blocks to be integrated into communication libraries such as NCCL.

\section{Conclusion}
We investigated the constraints and limitations, in software and hardware, of the conventional symmetric and synchronous approach to collective communication for hybrid TP \& SP LLM training, particularly when a straggler arises in the parallel group.
We demonstrated how advanced software and hardware optimization techniques, such as TPO and NVLS, are not always compatible with each other, and how they may end up impeding instead of improving distributed training performance as they were intended to.
Finally, we proposed an asymmetric and (semi-)asynchronous approach to collective communication, aligned with constraints of modern GPU platforms, which can alleviate the latent straggler effects and improve overall distributed training performance.




\bibliographystyle{IEEEtranS}
\bibliography{99_references}

\end{document}